\documentclass{article}

\PassOptionsToPackage{round,authoryear}{natbib}

\usepackage[final,dblblindworkshop]{neurips_2026}
\workshoptitle{AI for Drug Discovery}

\usepackage[utf8]{inputenc}
\usepackage[T1]{fontenc}
\usepackage{amsmath}
\usepackage{amssymb}
\usepackage{amsfonts}
\usepackage{mathtools}
\usepackage{booktabs}
\usepackage{graphicx}
\usepackage{microtype}
\usepackage{xcolor}
\usepackage{hyperref}
\usepackage{booktabs}
\usepackage{tabularx}
\usepackage{array}
\usepackage{url}

\title{Dual-Loop Active Learning for Low-Data De Novo Molecular Generation under CNS and Docking Constraints}

\newcommand{\aff}[1]{\normalfont\footnotesize #1}

\author{%
  ShahZeb Khan$^{1,2,3}$ \qquad Chiara Pallara$^{1}$ \qquad Barbara Monti$^{2}$ \\
  Isaac Filella-Merce$^{1}$ \qquad Victor Guallar$^{1,4,5}$ \qquad Alexis Molina$^{1}$ \\[0.5em]
  \aff{$^{1}$Nostrum Biodiscovery S.L., Av.\ de Josep Tarradellas, 8-10, 3-2, 08029, Barcelona, Spain} \\
  \aff{$^{2}$Department of Pharmacy and Biotechnology, Alma Mater Studiorum--University of Bologna, Bologna, Italy} \\
  \aff{$^{3}$Department of Biomedicine, University of Barcelona, Barcelona, Spain} \\
  \aff{$^{4}$Barcelona Supercomputing Center (BSC), Pla\c{c}a d'Eusebi Guell, 1-3, 08034, Barcelona, Spain} \\
  \aff{$^{5}$ICREA, Pg.\ Lluis Companys 23, 08010, Barcelona, Spain} \\[0.4em]
  \aff{\texttt{shahzeb.khan@nostrumbiodiscovery.com}} \\
}

\begin{document}

\maketitle

\begin{abstract}
In drug discovery, designing new molecules for CNS targets is challenging when target-specific data is scarce and desirable properties cannot be reduced to a single reward. We study whether a pretrained chemical language model can be adapted under a constrained regime using nested active learning (AL). Starting with $138$ Salt-Inducible Kinase~3 (SIK3) related molecules, the inner loop filters new chemical entities (NCEs) for drug-likeness, synthetic accessibility (SA), novelty, and BBB-relevant descriptors; an outer loop uses Glide Standard Precision docking to select molecules and write them back into the training corpus. Across six iterations, the model repeatedly improves within fixed constraint levels: property-filter pass rates increase from $54.3\%$ to $60.9\%$ and docking-hit rates from $6.4\%$ to $7.4\%$ in the first iteration pair, with analogous recovery under stricter cutoffs. A fixed-corpus control does not show this recovery, supporting a role for iterative training corpus updating in guiding the search toward the desired chemical space. An alternative Chemformer setup with beam search decoding loses diversity under the same schedule. We therefore present AL as a promising low-data strategy for computationally constrained tasks such as CNS molecular design, while emphasising that the reported evidence is computational and requires experimental validation.
\end{abstract}

\section{Introduction}

Small molecule discovery with optimal pharmacokinetic and biological profiles within the vast drug-like chemical space (${10}^{60} - {10}^{100}$) is a central challenge in computational drug discovery. Generative models, especially Transformer-based language models, interpret SMILES as molecular language, enabling the generation of molecules with specific properties \citet{Schneider2020-hr, bagal2022molgpt, Irwin2022}. However, generative models are often limited to optimising a single property, restricting multi-property optimisation such as BBB permeability and target affinity. Moreover, large pre-trained models, when fine-tuned on scarce seeds, exhibit strong biases that limit their exploration capacity. 

To address these challenges, we build upon \cite{Filella-Merce2023-ji} work and introduce a feedback-based AL pipeline using a lightweight decoder-only Transformer pre-trained on ChEMBL \citep{Gaulton2012-pk}. Rather than simple fine-tuning, we iteratively expand the training set, steering the generator toward chemical space with the desired pharmacological profile. Our dual-loop AL uses an inner loop to optimise QED \citep{Bickertonetal2012}, SA \citep{Silva2016-cv}, and BBB permeability \citep{Gupta2019-zu}, and an outer loop to select candidates based on Glide docking scores. This layered selection approach enables progressive sampling of the desired chemical space. We test this approach on SIK3 \citep{Moriguchi2003}, a brain-expressed kinase implicated in neurodegeneration and circadian regulation \citep{Hayasaka2017-do, Lananna2018, Kang2009}. Despite clinical interest in SIK inhibitors \citep{Oster2024-aa, Temal-Laib2024-gf}, no BBB-permeable SIK3 inhibitors for CNS targets exist. 

We used two controlled comparisons: (1) an ablation experiment to show that training corpus expansion, not fine-tuning alone, contributes to effective exploration; (2) a Chemformer encoder-decoder model with a beam search decoding setup struggles to nudge when presented with sparse seed data compared to a decoder-only model with a temperature decoding setup. All metrics are computational; synthesis and experimental validation are ongoing. 

\section{Related Work}

\citep{Filella-Merce2023-ji} presented an AL pipeline that couples a VAE with an inner-loop filter on QED, SA, and Tanimoto novelty and an outer-loop filter on Glide docking scores, establishing AL as an effective way to explore chemical space and enrich for drug-like molecules with desirable pharmacological profiles. VAEs, while fast and controllable, rely on well-supported priors and become underconstrained with sparse seeds. Filella et al., 2023 did not report fixed-corpus controls, making it unclear if enrichment is due to corpus expansion or repeated fine-tuning. Transformers, pretrained on large corpora, offer an alternative for low-data targets, but their performance in AL remains unexplored. Here, we implement AL, with additional BBB constraints, for low-data SIK3 inhibitor design using a decoder-only Transformer. In addition to ablation experiments, we also compare to Chemformer with beam search decoding and isolate the impact of each component.

\section{Methods}

\subsection{Inner loop: Properties-based selection}
\label{sec:dual_loop}

\begin{figure}[t]
    \centering
    \vspace{-10pt} 
    \includegraphics[width=0.85\linewidth]{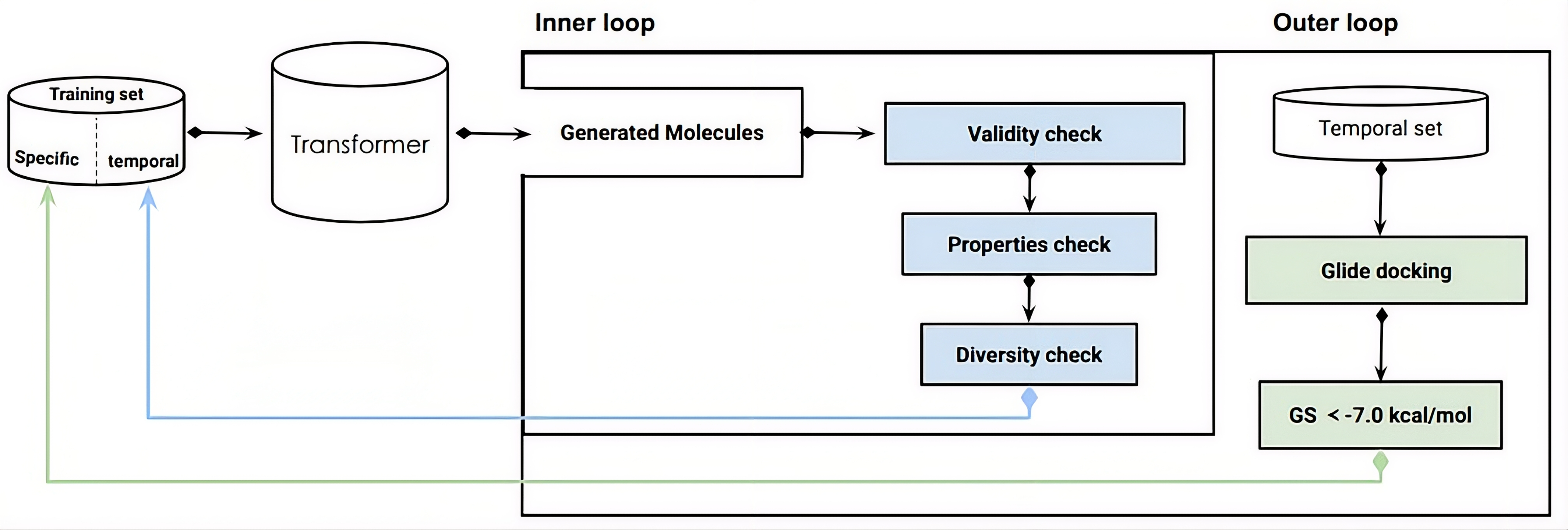}
    \vspace{-8pt}  
    \caption{Overview of the dual-loop AL workflow.}
    \label{fig:workflow}
    \vspace{-10pt} 
\end{figure}

The Pre-training setup is explained in ~\autoref{app:pretrain}. \autoref{fig:workflow} presents the workflow adopted in this study, whereas the descriptor cutoffs are provided in appendix \autoref{tab:cutoffs} and \autoref{tab:al_schedule}. We started the AL with a small SIK3 seed (138 molecules); the inner loop shifts sampling toward a CNS-relevant physicochemical profile while also maintaining novelty relative to the training set. The setup follows as; 

\begin{enumerate}\itemsep=0pt \parskip=0pt
    \item \textbf{Train} five epochs on $\mathcal{D}_k^{(i-1)}$ ($\mathcal{D}_k^{(0)}$ is the iteration seed).
    \item \textbf{Generate} $N_g=10{,}000$ SMILES by autoregressive sampling at temperature $1.2$.
    \item \textbf{Filter} for descriptor cutoffs:
    {\small\setlength{\abovedisplayskip}{2pt}\setlength{\belowdisplayskip}{2pt}
    \begin{equation}\label{eq:tanimoto}
        T(m,\mathcal{D}_k^{(i-1)})=\max_{m'\in\mathcal{D}_k^{(i-1)}}\frac{|A_m\cap A_{m'}|}{|A_m\cup A_{m'}|}<\tau_k
    \end{equation}}
    where $A$ is a Morgan fingerprint of radius $4$ and $2048$ bits.
    \item \textbf{Augment} $\mathcal{D}_k^{(i)}=\mathcal{D}_k^{(i-1)}\cup\{m:m\text{ passes}\}$.
\end{enumerate}

\subsection{Outer loop: docking-based selection}
\label{sec:outer_loop}

Property-compliant molecules may not always bind to the SIK3 pocket, so we next used a Glide docking score as a second-stage filter. We docked the combined inner-loop survivors to SIK3 using the Glide protocol in ~\autoref{app:glide_protocol}. We kept the molecules for which $G\le G_k$ (appendix \autoref{tab:al_schedule}) and wrote that set to $\mathrm{AL}_{0k}$ as $\mathcal{D}_{k+1}^{(0)}$ for starting training corpus of iteration $k+1$.

\subsection{Ablation with a fixed training set}
\label{sec:ablation}

To test whether extending the training corpus is necessary in AL, we compared the standard approach, adding molecules that meet selection criteria to the training set each iteration, with an ablation where the training set ($138$ SIK3 molecules) remained fixed across iterations. Both used identical AL protocols and selection criteria. This setup directly assessed whether corpus expansion, rather than fine-tuning alone, guides the distribution towards desired chemical space.

\subsubsection{Chemformer generative setup}
\label{sec:chemformer_al}

We compared generative setups within the same AL campaign and loop structure by fine-tuning Chemformer \citep{Irwin2022}, a BART encoder--decoder model \citep{lewis2020bart} pretrained on $10^{8}$ SMILES. Chemformer employs beam search with a width of $20$ (default settings used) for SMILES generation, whereas our decoder-only Transformer uses autoregressive sampling at temperature $1.2$. We started with the same SIK3 seed and followed the same inner-outer loop structure. Additional details in \autoref{app:chemformer}

\subsection{Post-AL \textit{in silico} validation}
\label{sec:post_al}
Post-AL fine-tuning, we evaluated a set of selected compounds for predicted preference over similar kinase pockets and for contact persistence in MD.

\textbf{Off-target kinase panel:} Glide scores on SIK3 do not address other kinases with similar pockets, so we used PickPocket \citep{tarasi2025evolutionary} to identify an off-target kinase panel that shares a similar ligand-binding pocket (only if mean pLDDT $\ge 60$). We retained MARK4, NUAK1, and AMPK for docking (appendix \autoref{tab:offtarget_panel}). Further explanation is in \autoref{app:offtarget}.

We prepared a set of candidates selected based on physicochemical property compliance, lowest docking score, and the presence of Ala145 and Thr142 H-bonds (Key interactions for stability and SIK selectivity \citep{Kack2024}, respectively) and docked them to the off-target grids (appendix \autoref{tab:offtarget_panel}). MARK4 and NUAK1 used a hinge H-bond constraint on Ala:135; AMPK was docked without a constraint. We defined selectivity versus off-target as; $\Delta_{\mathrm{sel}} = S_{\mathrm{best\,off}} - S_{\mathrm{8R4V}}$ with more negative $S$ indicating a better Glide score, so positive $\Delta_{\mathrm{sel}}>0$ indicates preference for 8R4V.

\textbf{Molecular dynamics:} To test whether key SIK3--ligand contacts persist beyond a static docked pose, we run all-atom molecular dynamics simulations (200~ns) on the selected candidates \citep{Maier2015, Jorgensen1983, Case2023, Ryckaert1977}. Full simulation protocols are provided in \autoref{app:md}. 

\section{Results}

\subsection{The dual loop enrichment}
\label{sec:result_in_loop}

\begin{figure}[t]
    \centering
    \vspace{-10pt}
    \includegraphics[width=0.85\linewidth]{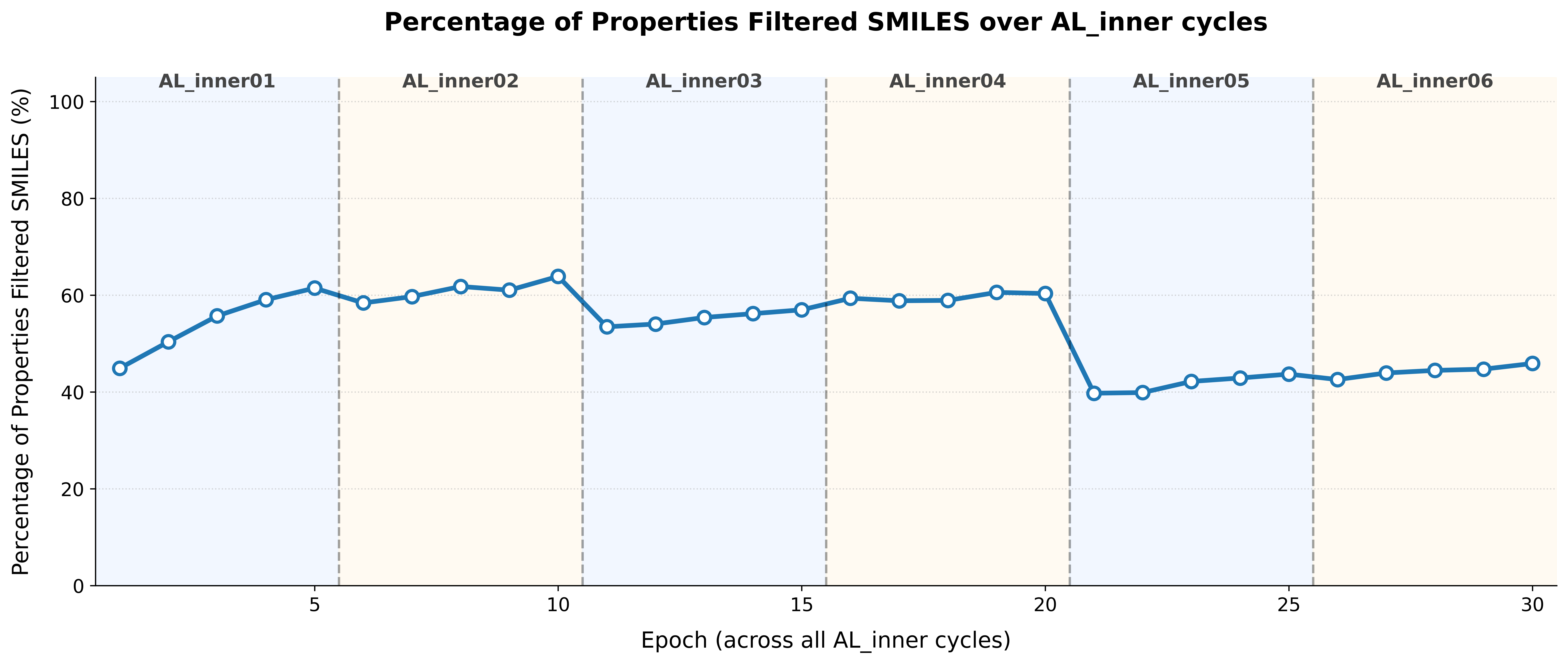}
    \vspace{-8pt}
    \caption{The percentage increase in molecules passing the physicochemical properties filters across each inner loop cycle. The cutoffs were updated every two iterations.}
    \label{fig:inner_loop_progress}
    \vspace{-10pt}
\end{figure}

To evaluate the trade-off between diversity and novelty, we tightened cutoffs every two iterations (appendix ~\autoref{tab:al_schedule}). Since SIK3 inhibitors must be BBB-permeable, we added a descriptor-based filter as described by \textit{Gupta et al.} (2019) \citep{Gupta2019-zu}. The proportion of molecules meeting the BBB-permeability criteria increased steadily across iteration pairs: from 54.3\% to 60.9\% (01--02), 55.2\% to 59.6\% (03--04), and 41.6\% to 44.3\% (05--06). This steady improvement shows the generative model’s progressive adaptation toward higher predicted BBB compliance, even as the cutoffs became more stringent. ~\autoref{fig:inner_loop_progress} provides a graphical overview

Molecules from inner loops were docked against SIK3; outer loop selection was based on Glide score ($\leq -7.0$ or $\leq -7.5$ kcal/mol) and Ala145 H-bond. The proportion passing these criteria increased as follows: 6.4\% to 7.4\% (01--02), 3.3\% to 4.5\% (04--05), and 4.8\% to 6.0\% (05--06). See \autoref{tab:iteration_results} and appendix \autoref{fig:outer_loops_1_6}. Tighter filters initially reduced pass rates, but subsequently increased them under the same criteria. This reflects the dual-loop process concentrating sampling with stricter filters.

\subsection{Nested AL comparators}
\label{sec:ablation-results}

In the AL ablation without training corpus expansion, there was no improvement in pass rates within iteration pairs, as shown in the appendix (\autoref{tab:ablation_inner}--\autoref{tab:ablation_Glide}, ~\autoref{fig:ablation_property_filtered}). In contrast, the complete AL setup with training corpus expansion increased pass rates (\autoref{tab:iteration_results}), indicating that expanding the training corpus is essential for improving generative model performance. Chemformer with beam search decoding (width $20$) did not improve pass rates under the same AL setup (appendix \autoref{tab:chemformer_results}), unlike the decoder-only Transformer with temperature ($1.2$) decoding. This convergence likely stems from several factors in the Chemformer setup. First, beam search returns high-likelihood sequences, and as the fine-tuned distribution sharpens, decoding can focus on a small number of modes. Second, because the property filters generated few molecules, the training set expanded slightly ($138\to{\sim}209$ SMILES), limiting distributional property correction at each AL step. 

\subsection{Post-AL in silico evaluation}

Off-target binding is a critical hurdle in drug discovery, where a molecule may bind to unintended proteins and compromise selectivity. To probe \textit{in silico} selectivity, six AL candidates (TF0200, TF0535, TF0719, TF1054, TF2362, TF2622) were docked to SIK3 (8R4V) and to three PickPocket-matched kinases, MARK4 (5ES1), NUAK1 (8UOI), and AMPK (4RER), under the Glide SP protocol. \autoref{tab:offtarget_docking_scores}, \autoref{fig:offtarget_docking_grouped_bar} and \autoref{fig:offtarget_selectivity_deltas} provided in the appendix show the off-target deltas for each candidate. Four of six candidates are SIK3-favored ($\Delta_{\mathrm{sel}}=+0.23$ to $+2.53$), with the clearest margins for TF0719, TF1054, and TF2362. Across the panel, MARK4 docking is consistently weaker than 8R4V, while NUAK1 and AMPK are the closest competitors. Overall, the docking panel supports preferential engagement of the SIK3 pocket for most prioritised candidates.

We conducted 200~ns all-atom MD simulations for the selected candidates (TF0200, TF0535, TF0719, TF1054, TF2362, TF2622) to determine the structural stability beyond the static pose. We tracked Ala145 and Thr142 H-bonds, critical for ligand stability and SIK selectivity, respectively. Across all six complexes, mean protein-backbone RMSD was $1.38$-$1.66$\,\AA{} and mean ligand RMSD was $0.76$-$1.50$\,\AA{}; both remained below $2$\,\AA{} for majority of frames ($\ge 93.9\%$ backbone; $\ge 97.7\%$ ligand). The mean minimum distance of the Ala145 contact was $2.90$–$3.12$\,\AA whereas Thr142 contact was present throughout at mean distance $2.90$-$3.05$\,\AA{} for TF0200, TF0719, TF1054, and TF2362, with intermittently longer separations for TF2622 ($3.25$\,\AA{}) and TF0535 ($3.52$\,\AA{}). These trajectories suggest that, in the simulated environment, the results are consistent with the docking poses.

\begin{table}[t]
    \centering
    \small
    \setlength{\tabcolsep}{3.5pt}
    \caption{Summary of AL iteration hyperparameter schedule and filtering results.}
    \label{tab:iteration_results}
    \begin{tabular}{ccccccc}
        \toprule
        \textbf{Iter} & \textbf{Tanimoto} & \textbf{QED} & \textbf{SA} & \textbf{Prop. Filtered} & \textbf{Glide Cutoff} & \textbf{Glide Filtered} \\
        \midrule
        01 & 0.6 & 0.5 & 6 & 54.3\% & $-7.0$ kcal/mol & 6.4\% \\
        02 & 0.6 & 0.5 & 6 & 60.9\% & --              & 7.4\% \\
        03 & 0.5 & 0.6 & 6 & 55.2\% & $-7.5$ kcal/mol & 3.3\% \\
        04 & 0.5 & 0.6 & 6 & 59.6\% & --              & 4.5\% \\
        05 & 0.4 & 0.7 & 5 & 41.6\% & --              & 4.8\% \\
        06 & 0.4 & 0.7 & 5 & 44.3\% & --              & 6.0\% \\
        \bottomrule
    \end{tabular}
\end{table}

\section{Discussion}

Our results show that AL with decoder-only Transformers can generate molecules with multi-property constraints, even from limited seed data. This strategy is broadly applicable to drug discovery, but experimental validation remains essential.

In our AL setup, BBB compliance increased steadily with each iteration pair, while having tighter diversity and novelty requirements (\autoref{tab:iteration_results} and ~\autoref{fig:inner_loop_progress}). The fixed-corpus ablation isolated the role of training-set expansion relative to extended fine-tuning alone, with the same AL schedule and filters. The difference in within-pair recovery observed in full AL (appendix \autoref{tab:ablation_inner}, ~\autoref{fig:ablation_property_filtered}) necessitates training corpus expansion. Importantly, the ablation maintains validity and scaffold diversity, suggesting that the performance regression is not attributable to mode collapse. The dual-loop update is what appears to internalise the multi-parameter CNS descriptor rules.

Comparing different setups under the same AL schedule provides a complementary contrast. With beam-search decoding, Chemformer's property-filter pass rate declined from 19.2\% to 0.7\% over five inner-loop cycles (appendix \autoref{tab:chemformer_results}), whereas our decoder-only setup with temperature sampling improved across all analogous cycles. Similarly, at the first outer loop: Chemformer AL01 returned a $2.35\%$ hit rate among docked poses, below the $6.4\%$ AL01 rate of our decoder-only setup, so fewer molecules were available to recondition the next training corpus. The subsequent narrowing likely reflects an interaction among beam decoding, pretrained encoder--decoder priors, and limited AL corpus growth when few molecules pass the filters. We do not attribute the performance gap solely to architecture; further benchmarking under different conditions can separate architecture and decoding-level bottlenecks.

Post-AL checks ask how far prioritised designs remain plausible once docking is treated as a multi-kinase, dynamic filter rather than a single-target score. On the PickPocket selected panel, four of six candidates retain $\Delta_{\mathrm{sel}}>0$ (appendix \autoref{tab:offtarget_docking_scores}), with the largest margins for TF0719, TF1054, and TF2362; MARK4 scores are consistently weaker than 8R4V, whereas NUAK1 and AMPK remain the closest competitors. The off-target \textit{in silico} validation step indicates modest selectivity; however, this alone does not confirm experimental kinase assay results. MD simulations of the top candidates provide additional insight beyond static docking poses. Consistent with the docking, 200~ns trajectories preserve the ligand--Ala145 hinge and the ligand--Thr142 back-pocket contact for approx 90\% of the trajectory, with intermittently longer Thr142 separations for TF0535 and TF2622. These observations support pose persistence under the simulated conditions and motivate experimental follow-up, but do not establish binding affinity or selectivity \textit{in vitro}.

\subsection*{Limitations}
This study contributes to Gen-AI approaches for \textit{de novo} drug design by presenting a physics-informed AL pipeline that, from limited seed data, enriches toward molecules satisfying desired multi-descriptor criteria. Off-target kinase Docking and MD provide complementary \textit{in silico} evidence, but they do not replace experimental binding, selectivity, or permeability assays. Current limitations include the need to synthesise and biochemically evaluate generated candidates, with \textit{in vivo} AD/circadian studies in progress as part of this project. The pipeline has been demonstrated on a single target (SIK3) with one seed set. Whether the observed AL enrichment generalises to targets with different pocket geometries, larger or smaller seed sets, or alternative generative setups (including Chemformer with temperature sampling, or our decoder-only model with beam search) remains a future continuation of the project.

\begin{ack}
This project was funded by the European Union within Marie Sk\l{}odowska-Curie Actions under grant agreement no.\ 101072895.
\end{ack}

\nocite{langley00}

\bibliographystyle{plainnat}
\bibliography{References_up1}

\newpage
\appendix 

\section{Decoder-only Transformer pre-training}
\label{app:pretrain}
We first pre-trained a decoder-only Transformer \citep{Radford2018, Vaswani2017} on a filtered subset of ChEMBL SMILES, then fine-tuned it with a dual-loop AL protocol that separates physicochemical filtering from Glide-based selection against SIK3. The ChEMBL database of 1.9 million molecules was filtered by QED score ($\geq 0.6$), SMILES length (15--120), canonicalised, deduplicated, and sanitised to remove salts and rare heavy atoms, yielding $689{,}156$ SMILES \citep{Gaulton2012-pk}. Tokenization followed \citet{Schwaller2018} to retain two-character atoms (Cl, Br) as single tokens, dropping tokens with corpus frequency $<500$ for a final vocabulary of $|\mathcal{V}|=36$ ($33$ chemical $+\,3$ special: $\langle\mathrm{PAD}\rangle$, $\langle\mathrm{START}\rangle$, $\langle\mathrm{END}\rangle$). SIK3-specific molecules from PubChem underwent similar pre-filtering before fine-tuning.

Token embeddings ($d_{\mathrm{model}}=256$; $\mathcal{N}(0,0.02)$) are scaled by $\sqrt{d_{\mathrm{model}}}$ and added to a fixed sinusoidal positional encoding over $T=119$. The model has $L=6$ decoder blocks, each with causal multi-head self-attention ($H=8$, $d_k=32$, dropout $0.1$), a position-wise FFN ($256{\to}1024{\to}256$, GELU), and residual LayerNorm. The output head $\mathbf{W}_o\in\mathbb{R}^{36\times 256}$ uses Xavier initialization. We enforced left-to-right generation with the causal mask

\begin{equation}
  \mathbf{M}_{ij} =
  \begin{cases}
    0       & i \geq j \\
    -\infty & i < j.
  \end{cases}
  \label{eq:causal_mask}
\end{equation}

and trained next-token prediction with $\langle\mathrm{PAD}\rangle$ ignored:

\begin{equation}
  \mathcal{L}_{\mathrm{pre}} =
  -\frac{1}{|\mathcal{D}|}
  \sum_{\mathbf{x}\in\mathcal{D}}
  \sum_{t=1}^{T}
  \mathbf{1}[x_t \neq \langle\mathrm{PAD}\rangle]\,
  \log p_{\theta}(x_t \mid x_{<t}).
  \label{eq:pretrain_loss}
\end{equation}

The model was trained for $200$ epochs with optimizer AdamW (learning rate $\eta_{\max}=3\times10^{-4}$, weight decay $10^{-3}$), gradient clipping at $\ell_2$ norm $1.0$. The learning-rate multiplier is linear warmup for $E_{\mathrm{wu}}=5$ epochs, then cosine decay to a floor of $10^{-6}$:

\begin{equation}
  \lambda(e)=
  \begin{cases}
    (e+1)/E_{\mathrm{wu}} & e < E_{\mathrm{wu}}, \\[2pt]
    \tfrac12\bigl(1+\cos\pi\frac{e-E_{\mathrm{wu}}}{E-E_{\mathrm{wu}}}\bigr)\,(1-10^{-6})+10^{-6} & \text{otherwise.}
  \end{cases}
  \label{eq:lr_sched}
\end{equation}

The target-specific multi-constrained fine-tuning setup follows as; 

\begin{enumerate}
    \item \textbf{Train} five epochs on $\mathcal{D}_k^{(i-1)}$ ($\mathcal{D}_k^{(0)}$ is the iteration seed).
    \item \textbf{Generate} $N_g=10{,}000$ SMILES by ancestral sampling at temperature $1.2$.
    \item \textbf{Filter} for RDKit validity and uniqueness, the descriptor bounds in appendix \autoref{tab:cutoffs} and \autoref{tab:al_schedule}, and Tanimoto novelty
    \begin{equation}
    T(m,\mathcal{D}_k^{(i-1)})=\max_{m'\in\mathcal{D}_k^{(i-1)}}\frac{|A_m\cap A_{m'}|}{|A_m\cup A_{m'}|}<\tau_k,
    \label{eq:tanimoto}
    \end{equation}
    where $A$ is a Morgan fingerprint of radius $4$ and $2048$ bits.
    \item \textbf{Augment} $\mathcal{D}_k^{(i)}=\mathcal{D}_k^{(i-1)}\cup\{m:m\text{ passes}\}$.
\end{enumerate}

\section{SIK3 Glide docking protocol}
\label{app:glide_protocol}

We docked against SIK3 (PDB 8R4V) \citep{Kack2024} in Schr\"odinger 2024-4 \citep{Schrodinger2024_1}. LigPrep flags were \texttt{-ph 7.4 -pht 0.5 -bff 16 -s 4 -epik} (pH $7.4\pm0.5$, OPLS\_2005, at most four stereoisomers, Epik ionization) \citep{Sastry2013}. Glide jobs specified \texttt{FORCEFIELD OPLS\_2005} and \texttt{PRECISION SP} \citep{Friesner2004}. We centered the receptor grid on the co-crystallized ligand at $(-1.91,-60.07,-4.15)$ with an outer box of $29.9$\,\AA{}. We applied a hydrogen-bond constraint on the Ala145 backbone NH (Glide feature \texttt{A:ALA:145:H}), a hinge contact known for ligand stability in the pocket.

\section{Chemformer generative setup}
\label{app:chemformer}

To compare generative setups under the same AL setup and loop structure, we fine-tuned Chemformer \citep{Irwin2022}, a BART encoder--decoder \citep{lewis2020bart} pretrained with a denoising objective on $10^{8}$ SMILES, and generated candidates by beam search. The checkpoint used here has approximately $44$ million parameters: $d_{\mathrm{model}}=512$, $L=6$, $H=8$, FFN $2048$, GELU, dropout $0.1$, $|\mathcal{V}|=523$, maximum length $512$. The encoder uses unconstrained self-attention,

\begin{equation}
  \mathrm{MHA}_{\mathrm{full}}(Q,K,V)=
  \mathrm{softmax}\!\left(\frac{QK^{\top}}{\sqrt{d_k}}\right)V,
  \label{eq:bidir_attn}
\end{equation}

whereas our decoder-only model, in the main AL runs, generates by autoregressive sampling at temperature $1.2$. We started with the same SIK3 seed, AdamW ($\eta=5\times10^{-5}$, weight decay $0$), batch size $128$, five epochs per inner cycle, gradient clip $1.0$, mixed precision (16-bit), the learning-rate schedule with $8{,}000$ warmup steps, and random seed $37$. The fine-tuning loss is

\begin{equation}
  \mathcal{L}_{\mathrm{ft}}^{(k)} =
  -\frac{1}{\lvert\mathcal{D}_{k}\rvert}
  \sum_{\mathbf{x}\in\mathcal{D}_{k}}
  \sum_{t=1}^{T}
  \log p_{\psi}\!\left(
    x_t \mid x_{<t},\,\mathbf{H}^{(L)}(\mathbf{x})
  \right).
  \label{eq:chemformer_ft}
\end{equation}

In each inner cycle, we generated $10{,}000$ SMILES via beam search with a width of $20$ (the default parameter in Chemformer). We apply the same property-config filters as in appendix \autoref{tab:cutoffs}. Outer-loop glide-docking followed ~\autoref{app:glide_protocol}. Since architecture and decoding both differ from the main pipeline, we interpret differences as setup-level outcomes under a shared AL schedule rather than as an isolated effect of the backbone alone.

\section{Off-target kinase panel}
\label{app:offtarget}

SIKs have a small threonine at position 142 (Thr142) which makes the back pocket accessible, while related kinases such as AMPK have a larger gatekeeper at this position (methionine or leucine). This difference explains why replacing methoxy with difluoromethoxy groups in GLPG3312 completely removed AMPK activity (steric clash with the methionine gatekeeper). In contrast, it established a stabilising hydrogen bond with threonine in SIKs (Thr142-specific targeting for SIK selectivity), as shown by Galapagos \citep{TemalLaib2023, Peixoto2024, Kack2024}. We also filtered outer-loop molecules for hydrogen bonding to Thr142, resulting in a more diverse set of molecules predicted to form hydrogen bonds to the SIK-selective back pocket.

Because a molecule that passes all filtering criteria might not always bind selectively to SIK3, we performed \textit{in silico} off-target docking. We obtained binding-site embeddings with PickPocket \citep{tarasi2025evolutionary} for kinase structures from KLIFS \citep{kanev2021klifs}. We used one experimental PDB per kinase when available; otherwise, we kept an AlphaFold model \citep{jumper2021highly} only if mean pLDDT $\ge 60$. We computed pairwise Euclidean distances between pocket embeddings and treated sites with distance $<10$ relative to SIK3 as similar pockets. The kinases retained for docking were MARK4 (PDB 5ES1), NUAK1 (PDB 8UOI/8OUI), and AMPK (PDB 4RER) (appendix \autoref{tab:offtarget_panel}).

We prepared six candidates (TF0200, TF0535, TF0719, TF1054, TF2362, TF2622) selected based on multiple parameters, and docked them to the three off-target grids in appendix \autoref{tab:offtarget_panel}. MARK4 and NUAK1 used a hinge H-bond constraint on \texttt{A:ALA:135:H}; AMPK was docked without that constraint. We defined selectivity versus the strongest off-target as

\begin{equation}
\Delta_{\mathrm{sel}} = S_{\mathrm{best\,off}} - S_{\mathrm{8R4V}},
\label{eq:delta_sel}
\end{equation}

with more negative $S$ indicating a better Glide score, so positive $\Delta_{\mathrm{sel}}>0$ indicates preference for 8R4V.

\section{Molecular Dynamics Simulations}
\label{app:md}
All-atom MD simulations of protein-ligand complexes were run using Amber \citep{Case2023}. Ligand parameters were derived from Jaguar QM calculations (B3LYP/6-31G(d), PCM charges) and the AMBER force field \citep{Jaguar2024, Cossi2003, Wang2004}. Systems used ff14SB protein force field, TIP3P water, and neutralizing Na$^+$/Cl$^-$ ions, prepared via PDB4amber and tLeap \citep{Maier2015, Jorgensen1983, Case2023}.

Each system underwent energy minimization (50 kcal/mol/\AA{}$^2$ restraints on protein/ligand, then H-atoms only), gradual heating (100-- 300 K, NVT $\to$ NPT), and equilibration with stepwise restraint release (protein: 50$\to$0.5, ligand: 50$\to$0.1 kcal/mol/\AA{}$^2$). Production runs used 200 ns NPT simulations (300K, 1 atm) with 2 fs timesteps, SHAKE constraints \citep{Ryckaert1977}, and coordinates saved every 100 ps.

\newpage

\begin{figure}[t]
    \centering
    \parbox{0.9\textwidth}{%
        \centering
        \includegraphics[width=\linewidth]{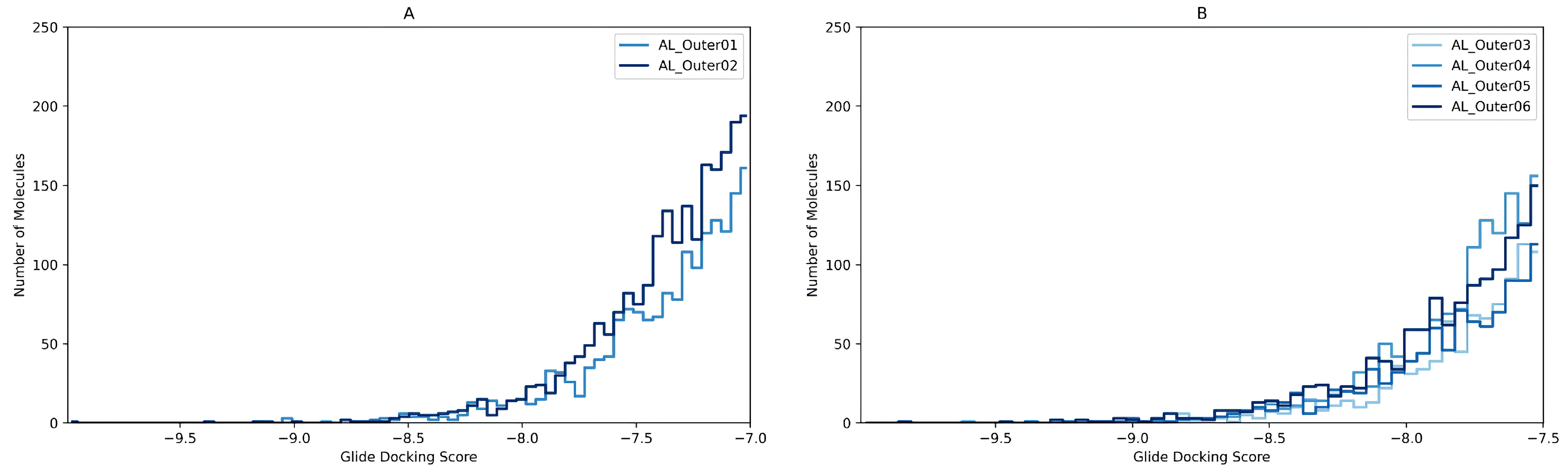}
        \caption{The number of molecules passing the Glide score cutoff. (A) outer loops 1-2 at -7.0 kcal/mol gscore cutoff (B) outer loops 3-6 at -7.5 kcal/mol Glide score cutoff}
        \label{fig:outer_loops_1_6}
    }
\end{figure}

\begin{figure}[t]
    \centering
    \parbox{0.9\textwidth}{%
        \centering
        \includegraphics[width=\linewidth]{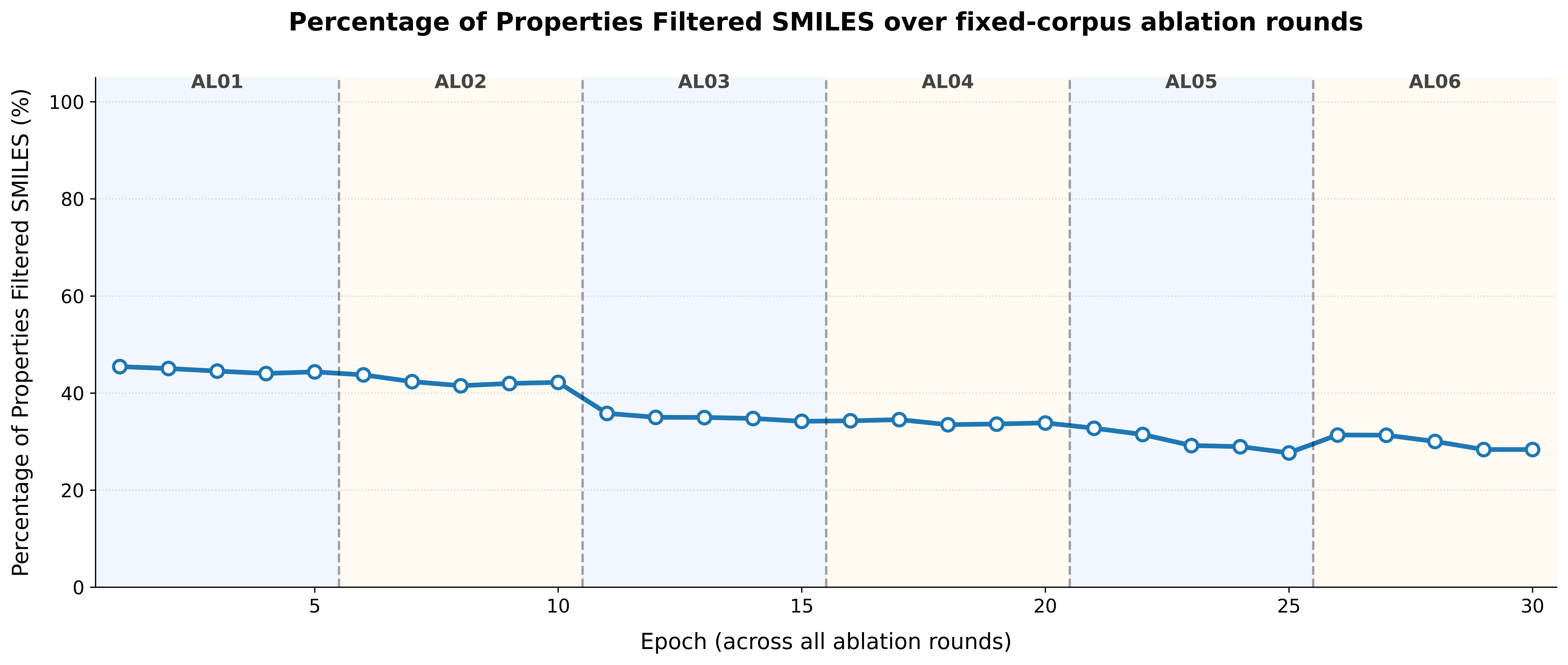}
        \caption{Fraction of valid SMILES passing the physicochemical and Tanimoto filters in the fixed-corpus ablation. Shaded blocks are the six rounds; Tanimoto, QED, and SA bounds were tightened every two iterations.}
        \label{fig:ablation_property_filtered}
    }
\end{figure}

\begin{figure}[t]
    \centering
    \parbox{0.9\textwidth}{%
        \centering
        \includegraphics[width=\linewidth]{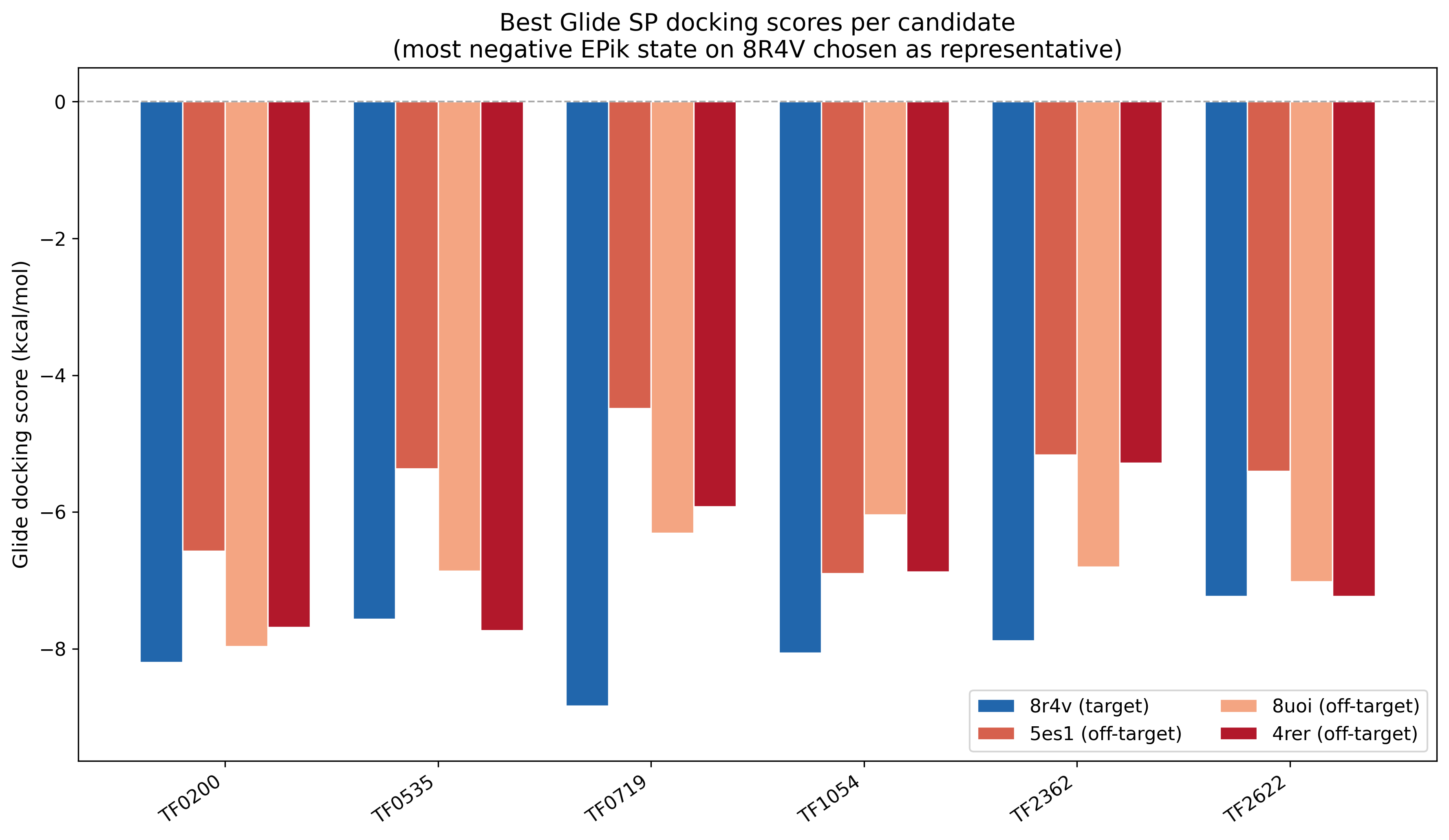}
        \caption{Best Glide SP docking scores across the SIK3 target (8R4V) and three similarity-matched off-target kinases. Lower scores indicate stronger predicted binding.}
        \label{fig:offtarget_docking_grouped_bar}
    }
\end{figure}

\begin{figure}[t]
    \centering
    \parbox{0.9\textwidth}{%
        \centering
        \includegraphics[width=\linewidth]{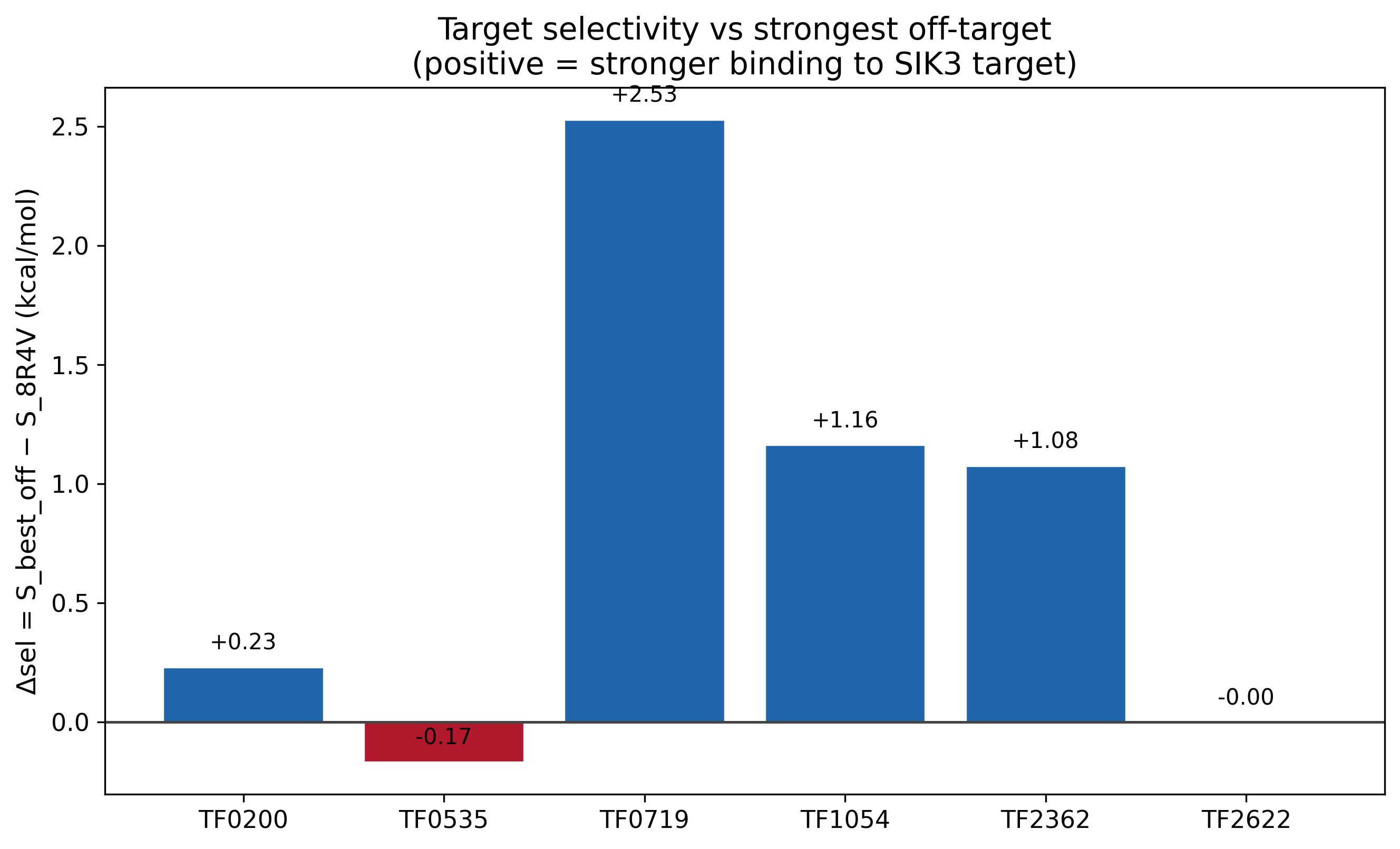}
        \caption{Selectivity proxy $\Delta_{\mathrm{sel}} = S_{\mathrm{best\,off}} - S_{\mathrm{8R4V}}$ for each candidate. Positive values indicate that the strongest off-target docking remains weaker than SIK3 target docking.}
        \label{fig:offtarget_selectivity_deltas}
    }
\end{figure}

\begin{table}[t]
    \centering
    \small
    \caption{Fixed inner-loop descriptor bounds for BBB permeability calculations as per Gupta et al., 2019}
    \label{tab:cutoffs}
    \begin{tabularx}{\textwidth}{@{}
        >{\centering\arraybackslash}X
        >{\centering\arraybackslash}X
        >{\centering\arraybackslash}X
        >{\centering\arraybackslash}X
        >{\centering\arraybackslash}X
        >{\centering\arraybackslash}X
        >{\centering\arraybackslash}X
    @{}}
        \toprule
        \textbf{Property} & \textbf{Bound} \\
        \midrule
        Molecular weight & $[50,600]$ \\
        $\log P$ & $[0,4]$ \\
        TPSA & $[0,90]$ \\
        H-bond donors & $[0,3]$ \\
        O/N count & $[0,5]$ \\
        \bottomrule
    \end{tabularx}
\end{table}

\begin{table}[t]
    \centering
    \small
    \caption{AL iteration protocol. Hyperparameter schedule for each inner--outer iteration $k$.}
    \label{tab:al_schedule}
    \setlength{\tabcolsep}{3.5pt}
    \begin{tabularx}{\textwidth}{@{}
        >{\centering\arraybackslash}X
        >{\centering\arraybackslash}X
        >{\centering\arraybackslash}X
        >{\centering\arraybackslash}X
        >{\centering\arraybackslash}X
        >{\centering\arraybackslash}X
        >{\centering\arraybackslash}X
    @{}}
        \toprule
        $k$ & $B$ & $E_{\mathrm{wu}}$ & $\tau_k$ & QED & SA & $G_k$ \\
        \midrule
        1 & 64  & 1 & $0.6$ & $[0.5,1]$ & $[0,6]$ & $-7.0$ \\
        2 & 128 & 2 & $0.6$ & $[0.5,1]$ & $[0,6]$ & $-7.0$ \\
        3 & 128 & 2 & $0.5$ & $[0.6,1]$ & $[0,6]$ & $-7.5$ \\
        4 & 128 & 2 & $0.5$ & $[0.6,1]$ & $[0,6]$ & $-7.5$ \\
        5 & 128 & 2 & $0.4$ & $[0.7,1]$ & $[0,5]$ & $-7.5$ \\
        6 & 128 & 2 & $0.4$ & $[0.7,1]$ & $[0,5]$ & $-7.5$ \\
        \bottomrule
    \end{tabularx}
\end{table}

\begin{table}[t]
  \centering
  \small
  \setlength{\tabcolsep}{3.5pt}
  \caption{Off-target docking panel. Constraints are Glide H-bond features.}
  \label{tab:offtarget_panel}
  \begin{tabularx}{\textwidth}{@{}
    >{\centering\arraybackslash}X
    >{\centering\arraybackslash}X
    >{\centering\arraybackslash}X
    >{\centering\arraybackslash}X
    >{\centering\arraybackslash}X
    >{\centering\arraybackslash}X
    >{\centering\arraybackslash}X
    @{}}
    \toprule
    Kinase & PDB & Role & H-bond constraint \\
    \midrule
    SIK3 & 8R4V & on-target & \texttt{A:ALA:145:H} \\
    MARK4 & 5ES1 & off-target & \texttt{A:ALA:135:H} \\
    NUAK1 & 8UOI & off-target & \texttt{A:ALA:135:H} \\
    AMPK & 4RER & off-target & none \\
    \bottomrule
  \end{tabularx}
\end{table}

\begin{table}[t]
    \centering
    \small
    \setlength{\tabcolsep}{3.5pt}
    \caption{Inner-loop property-filter rates with a fixed training set of $138$ SMILES. Ablation pass rates are the fraction of valid SMILES meeting the Tanimoto/QED/SA bounds. Dual-loop AL rates are from \autoref{tab:iteration_results}.}
    \label{tab:ablation_inner}
    \begin{tabularx}{\textwidth}{@{}
        >{\centering\arraybackslash}X
        >{\centering\arraybackslash}X
        >{\centering\arraybackslash}X
        >{\centering\arraybackslash}X
        >{\centering\arraybackslash}X
        >{\centering\arraybackslash}X
        >{\centering\arraybackslash}X
    @{}}
        \toprule
        \textbf{Iteration} & \textbf{AL (\%)} & \textbf{Abl.\ mean (\%)} & \textbf{Cycle $1\to 5$ (\%)} & \textbf{$n$ filtered} \\
        \midrule
        01 & 54.3 & 44.7 & $45.4\to 44.4$ & $21{,}807$ \\
        02 & 60.9 & 42.4 & $43.7\to 42.2$ & $20{,}608$ \\
        03 & 55.2 & 35.0 & $35.8\to 34.2$ & $16{,}837$ \\
        04 & 59.6 & 34.0 & $34.3\to 33.9$ & $16{,}166$ \\
        05 & 41.6 & 30.0 & $32.8\to 27.7$ & $14{,}136$ \\
        06 & 44.3 & 29.9 & $31.4\to 28.4$ & $13{,}952$ \\
        \bottomrule
    \end{tabularx}
\end{table}

\begin{table}[t]
    \centering
    \small
    \setlength{\tabcolsep}{4pt}
    \caption{Outer-loop Glide SP on combined inner-loop survivors of the fixed-corpus ablation. Hits use the schedule cutoffs ($G\le -7.0$ in rounds~01--02; $G\le -7.5$ in rounds~03--06). Pass rates are relative to successfully docked poses; median scores are over those poses.}
    \label{tab:ablation_Glide}
    \begin{tabularx}{\textwidth}{@{}
        >{\centering\arraybackslash}X
        >{\centering\arraybackslash}X
        >{\centering\arraybackslash}X
        >{\centering\arraybackslash}X
        >{\centering\arraybackslash}X
        >{\centering\arraybackslash}X
        >{\centering\arraybackslash}X
    @{}}
        \toprule
        \textbf{Iteration} & \textbf{Docked} & \textbf{Cutoff} & \textbf{Hits} & \textbf{Pass (\%)} & \textbf{Median $G$} \\
        \midrule
        01 & $21{,}721$ & $-7.0$ & $1{,}206$ & 5.55 & $-5.54$ \\
        02 & $20{,}514$ & $-7.0$ & $1{,}124$ & 5.48 & $-5.52$ \\
        03 & $16{,}755$ & $-7.5$ & $253$ & 1.51 & $-5.52$ \\
        04 & $16{,}096$ & $-7.5$ & $227$ & 1.41 & $-5.51$ \\
        05 & $14{,}100$ & $-7.5$ & $163$ & 1.16 & $-5.48$ \\
        06 & $13{,}913$ & $-7.5$ & $160$ & 1.15 & $-5.47$ \\
        \bottomrule
    \end{tabularx}
\end{table}

\begin{table}[ht]
    \centering
    \small
    \caption{Chemformer beam-search setup: inner-loop metrics across AL cycles. Validity remains high, but uniqueness, property-filter pass rate, and scaffold diversity decline progressively.}
    \label{tab:chemformer_results}
    \begin{tabularx}{\textwidth}{@{}
        >{\centering\arraybackslash}X
        >{\centering\arraybackslash}X
        >{\centering\arraybackslash}X
        >{\centering\arraybackslash}X
        >{\centering\arraybackslash}X
        >{\centering\arraybackslash}X
        >{\centering\arraybackslash}X
    @{}}
        \toprule
        \textbf{Cycle} & \textbf{Validity} & \textbf{Uniqueness (\%)} & \textbf{Pass rate (\%)} & \textbf{Unique scaffolds} \\
        \midrule
        1  & 0.998 & 73.9  & 19.2 & 981 \\
        2  & 0.997 & 50.8  & 6.2  & 425 \\
        3  & 0.999 & 27.0  & 2.2  & 186 \\
        4  & 0.999 & 19.1  & 0.9  & 89  \\
        5  & 0.999 & 15.5  & 0.7  & 61  \\
        \bottomrule
    \end{tabularx}
\end{table}

\begin{table}[t]
    \centering
    \small
    \setlength{\tabcolsep}{4pt}
    \caption{Best Glide SP docking scores for off-target selectivity. Values are the most negative docking scores (kcal/mol) for the Epik state that yields the best 8R4V score per candidate. $S_{\mathrm{best\,off}}$ is the most negative among MARK4/NUAK1/AMPK, and $\Delta_{\mathrm{sel}}>0$ indicates preference for SIK3 (8R4V).}
    \label{tab:offtarget_docking_scores}
    \begin{tabularx}{\textwidth}{@{}
        >{\centering\arraybackslash}X
        >{\centering\arraybackslash}X
        >{\centering\arraybackslash}X
        >{\centering\arraybackslash}X
        >{\centering\arraybackslash}X
        >{\centering\arraybackslash}X
        >{\centering\arraybackslash}X
    @{}}
        \toprule
        \textbf{ID} & \textbf{8R4V} & \textbf{5ES1} & \textbf{8UOI} & \textbf{4RER} & \textbf{$\Delta_{\mathrm{sel}}$} \\
        \midrule
        TF0200 & -8.20 & -6.57 & -7.97 & -7.69 & +0.23 \\
        TF0535 & -7.56 & -5.37 & -6.87 & -7.73 & -0.17 \\
        TF0719 & -8.84 & -4.48 & -6.31 & -5.92 & +2.53 \\
        TF1054 & -8.06 & -6.90 & -6.04 & -6.88 & +1.16 \\
        TF2362 & -7.88 & -5.17 & -6.81 & -5.29 & +1.08 \\
        TF2622 & -7.23 & -5.40 & -7.02 & -7.23 & -0.00 \\
        \bottomrule
    \end{tabularx}
\end{table}

\end{document}